\documentclass[RNAAS,trackchanges]{aastex701}

\usepackage{graphicx}
\usepackage{amsmath}
\usepackage{comment}

\newcommand{\Mbar}{\overline{M}}
\newcommand{\mbar}{\overline{m}}

\begin{document}

\title{First Distance Measurements to a Galaxy from the Roman Space Telescope: The Fornax Dwarf FCC~25}

\correspondingauthor{Yimeng Tang}
\email{ymtang@ucsc.edu}

\author[0000-0003-2876-577X]{Yimeng Tang}
\affiliation{Department of Astronomy \& Astrophysics, University of California Santa Cruz, 1156 High Street, Santa Cruz, CA 95064, USA}
\email{ymtang@ucsc.edu}

\author[0000-0003-2473-0369]{Aaron J.\ Romanowsky}
\affiliation{Department of Astronomy \& Astrophysics, University of California Santa Cruz, 1156 High Street, Santa Cruz, CA 95064, USA}
\affiliation{Department of Physics \& Astronomy, San Jos\'e State University, One Washington Square, San Jose, CA 95192, USA}
\email{aaron.romanowsky@sjsu.edu}

\author[0000-0001-9742-3138]{Kevin A.\ Bundy}
\affiliation{Department of Astronomy \& Astrophysics, University of California Santa Cruz, 1156 High Street, Santa Cruz, CA 95064, USA}
\email{kbundy@ucsc.edu}

\begin{abstract}

We present the first estimates of distance to a galaxy from Nancy Grace Roman Space Telescope commissioning observations, targeting the early-type dwarf galaxy FCC~25, in close proximity on the sky to NGC~1316 (Fornax A). Using archival imaging mosaics in the F062, F146, and F158 filters, we obtain surface brightness fluctuation (SBF) distances of $22.0^{+1.2}_{-1.3}$, $20.7^{+1.8}_{-1.7}$, and $20.7^{+1.5}_{-1.3}$~Mpc, respectively, confirming the association of the galaxy with the Fornax cluster. We also carry out fits to the near-infrared tip of the red giant branch (TRGB), giving distance estimates of $20.5^{+1.0}_{-0.9}$~Mpc (F146) and $20.1^{+1.6}_{-1.1}$~Mpc (F158). These distances are mutually consistent and agree with the $\sim 20$~Mpc distance to the Fornax cluster. This demonstration highlights the potential of Roman F158 SBF for measuring distances to large samples of low-mass galaxies, motivating the development of empirical calibrations and an assessment of the achievable distance range at Roman survey depths.

\end{abstract}


\section{Introduction}

Measuring distances to low-mass galaxies beyond the Local Volume ($\gtrsim 10$~Mpc) remains a major bottleneck for studying satellite populations and environmental quenching: spectroscopy of faint quiescent dwarfs is observationally expensive, while resolving the TRGB requires imaging depth that grows rapidly with distance. SBF \citep{Tonry1988} offers an efficient alternative for semi-resolved dwarfs (e.g., \citealt{Cohen2018}). Because the fluctuation signal (dominated by giant red stars) is intrinsically much brighter in the near-infrared, the Nancy Grace Roman Space Telescope Wide Field Instrument (WFI), with its combination of high spatial resolution and wide-field coverage, will enable near-infrared SBF distance measurements for large populations of low-mass galaxies.

The Roman commissioning program 1060 targeted the Fornax~A (NGC~1316) field, providing an early on-sky test of optical and near-infrared SBF, including observations in F158, the filter shared by the Wide and Medium tiers of Roman's High-Latitude Wide-Area Survey (HLWAS). At $\sim 20$~Mpc \citep{Blakeslee2009}, the Fornax cluster lies in a regime where both SBF and TRGB distance measurements are feasible with the commissioning data. We focus on FCC~25\footnote{Other identifiers include NG~031, LSBG F358-101, and FDS26\_DWARF277. The galaxy appears to have no redshift reported in the literature.}, a nucleated dwarf elliptical (stellar mass $M_\star \sim 5\times10^{7}\ M_\odot$; \citealt{Su2021}) at a projected separation of $0.28^\circ$ ($\sim 100$~kpc) from NGC~1316, deriving SBF distances in F062, F146, and F158 and comparing them with TRGB distances derived from Roman near-infrared color--magnitude diagrams of stars, as well as with the established distance to the Fornax cluster.

\section{Data, Analysis, and Results}

We use Roman WFI commissioning observations from program~1060\footnote{\url{https://roman-docs.stsci.edu/roman-news-hub/roman-commissioning-datasets/image-mosaics-datasets}} in F062, F146, and F158, with total integration times at the position of FCC~25 of 11500~s in F062, and 5800~s each in F146 and F158. All analyses are performed on the Level~3 products (single-visit mosaics) downloaded from MAST. Following \citet{Tang2026}, we use GALFIT \citep{Peng2002} in each band to fit and subtract a 2D S\'ersic galaxy model and a local sky plane, normalize the residual image by the square root of the galaxy model, and mask the galaxy center and sources detected above $3\sigma$ in each mosaic. The SBF analysis is restricted to radii of $0.3$--$1.0$ effective radius ($R_{\rm e}$). We fit the azimuthally averaged power spectrum over $k=0.05$--$0.30$~pixel$^{-1}$ using a mask-convolved empirical PSF power spectrum constructed from nearby stars and an empirical noise power spectrum measured from off-galaxy blank-sky patches, which accounts for correlated resampling noise and contributions from faint unmasked sources. We account for variations in the PSF, source masking, and fitting frequency range in our uncertainty estimates. After correcting for Galactic extinction of $E(B-V)=0.02$~mag \citep{Schlegel1998}, we obtain apparent SBF magnitudes $\mbar_{\rm F062}=30.88^{+0.09}_{-0.10}$, $\mbar_{\rm F146}=28.91^{+0.18}_{-0.18}$, and $\mbar_{\rm F158}=28.59^{+0.15}_{-0.13}$~AB~mag.

\begin{figure*}
\centering
\includegraphics[width=\textwidth]{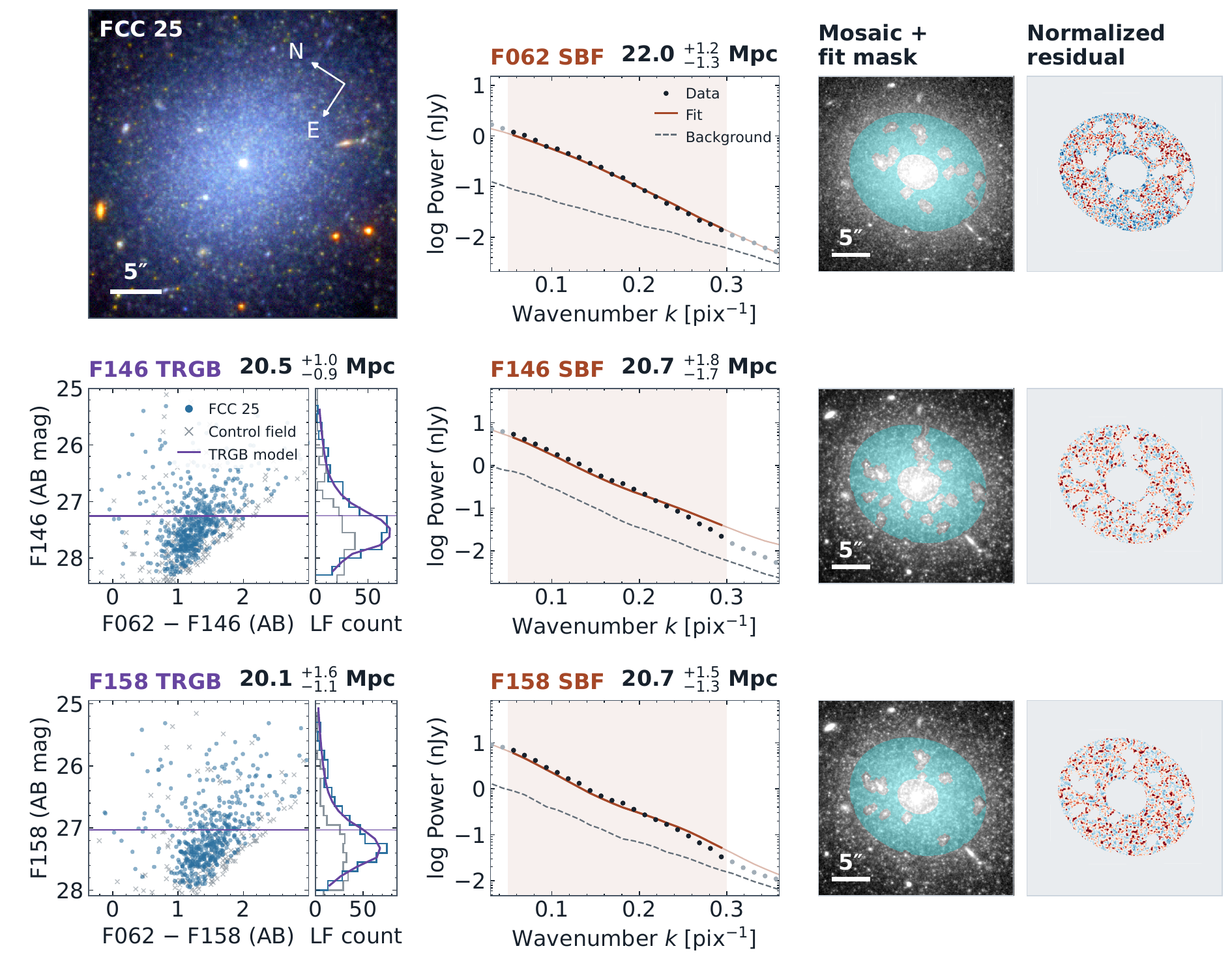}
\caption{Roman-based distance measurements for FCC~25. {\it Left column}: Roman public-release color image (NASA, STScI, Caltech/IPAC) (top; $30''\times30''$, or $2.9\times2.9$~kpc at 20~Mpc). Visual inspection shows the galaxy is resolved into stars and suggests Fornax cluster membership. Below are F062--F146 and F062--F158 color--magnitude diagrams of stars, and corresponding luminosity functions (with area-scaled control field histograms). {\it Middle}: SBF power spectra (shading indicates the fitted frequency range), with mosaics ({\it right}) showing the unmasked fitting regions in cyan, and normalized residual maps.\label{fig:dist}}
\end{figure*}

As a cross-check, we perform linear PSF matched-filter photometry of point sources within $1.7$--$3.2\ R_{\rm e}$ (with an outer control annulus spanning $3.7$--$5.0\ R_{\rm e}$) and select stars detected at ${\rm S/N}>3$ in each band. Accounting for the control background and for completeness and photometric errors from artificial-star tests, we forward-model the resulting F146 and F158 luminosity functions and use maximum likelihood to locate the TRGB discontinuity (e.g., \citealt{Makarov2006,Anand2021}). The two-band 50\% completeness limits are 27.6 (F146) and 27.4~AB~mag (F158), about 0.5~mag fainter than the TRGB. We adopt absolute TRGB magnitudes of $M_{\rm TRGB}=-4.32$ (F146) and $-4.50$~AB~mag (F158), obtained by transforming the James Webb Space Telescope NIRCam F150W TRGB calibration of \citet{Newman2024} to the Roman filters using FSPS \citep{Conroy2009} red-giant spectra. The resulting fits yield distances of $20.5^{+1.0}_{-0.9}$~Mpc in F146 and $20.1^{+1.6}_{-1.1}$~Mpc in F158.

We adopt the SBF calibration of \citet{Greco2021}\footnote{Re-integrating the MIST isochrones \citep{Choi2016} using filter-specific Vega-to-AB offsets shifts the AB $\Mbar$ values in Table~3 of \citet{Greco2021} by $-0.35$~mag in F062 and $+1.15$~mag in F158, owing to an apparent mix-up of the Vega-to-AB conversions in that table. The F146 calibration, which is not tabulated, is synthesized from the same isochrones.} for a 10~Gyr, $\mathrm{[Fe/H]}=-1.2$ simple stellar population ([Fe/H] expected from the mass--metallicity relation of \citealt{Kirby2013}), which agrees well with the observed optical and near-infrared colors of FCC~25 (e.g., $g-r=0.60$ from DECaLS, ${\rm F062-F158=0.71}$). Propagating the uncertainties associated with an age range of 8--12~Gyr and a 0.17~dex metallicity scatter yields $\Mbar_{\rm F062}=-0.82^{+0.06}_{-0.06}$, $\Mbar_{\rm F146}=-2.68^{+0.04}_{-0.03}$, and $\Mbar_{\rm F158}=-2.99^{+0.05}_{-0.03}$~AB~mag, corresponding to distances of $22.0^{+1.2}_{-1.3}$, $20.7^{+1.8}_{-1.7}$, and $20.7^{+1.5}_{-1.3}$~Mpc in F062, F146, and F158, respectively. The quoted uncertainties account for uncertainties in the stellar population calibration, the background contribution, and the measurement of the SBF signal itself.

Figure~\ref{fig:dist} summarizes the distance measurements. The SBF distances agree closely with those independently derived from Roman TRGB measurements and are consistent with the Fornax cluster SBF distance of $\sim 20$~Mpc, and with the TRGB distance to NGC~1316 of $19.6\pm0.4$~Mpc \citep{Freedman2019}. These results highlight the potential of F158 SBF for measuring distances to large samples of low-mass galaxies across the HLWAS Wide and Medium tiers. Realizing this potential will require robust empirical calibrations of Roman SBF magnitudes using Roman or optical colors, together with tests at nominal survey depths to quantify the achievable distance range.

\begin{acknowledgments}

Supported by the Division of Research and Innovation at San Jos\'e State University under Award Number 25-RSG-08-135.

\end{acknowledgments}

\bibliography{references}{}
\bibliographystyle{aasjournalv7}

\end{document}